\documentclass[conference, a4paper]{IEEEtran}
\IEEEoverridecommandlockouts
\usepackage{cite}
\usepackage{amsmath,amssymb,amsfonts}
\usepackage{algorithmic}
\usepackage{graphicx}
\usepackage{textcomp}
\usepackage{comment}
\usepackage{array}
\usepackage{booktabs}
\usepackage{ragged2e}
\usepackage{threeparttable}
\usepackage{tabularx}
\usepackage{multirow}
\usepackage{subcaption}
\usepackage{enumitem}
\usepackage{orcidlink}
\hypersetup{hidelinks}
\usepackage[table]{xcolor}

\usepackage{tikz}
\usetikzlibrary{positioning,calc,arrows.meta,fit,backgrounds}

\definecolor{matchhdr}{RGB}{236,243,248}
\definecolor{maskedhdr}{RGB}{232,240,247}
\definecolor{correctedhdr}{RGB}{225,242,227}
\definecolor{residualhdr}{RGB}{239,232,247}
\definecolor{impacthdr}{RGB}{255,243,222}
\definecolor{dangerhdr}{RGB}{251,226,226}
\definecolor{campaignhdr}{RGB}{241,241,241}
\definecolor{dangerzero}{RGB}{248,248,248}

\usepackage[a4paper, total={184mm,239mm}]{geometry}
\def\BibTeX{{\rm B\kern-.05em{\sc i\kern-.025em b}\kern-.08em
    T\kern-.1667em\lower.7ex\hbox{E}\kern-.125emX}}
\begin{document}
\newcommand{\circled}[1]{\textcircled{\scriptsize #1}}

\title{relAXI: A Hybrid TMR--ECC AXI4 Crossbar with Soft-Error Containment}

\author{
    \IEEEauthorblockN{%
    Chaoqun Liang\orcidlink{0009-0008-0556-7758}\IEEEauthorrefmark{1}, %
    Luca Benini\orcidlink{0000-0001-8068-3806}\IEEEauthorrefmark{1}\IEEEauthorrefmark{2}, %
    Davide Rossi\orcidlink{0000-0002-0651-5393}\IEEEauthorrefmark{1}\IEEEauthorrefmark{3}, %
    Angelo Garofalo\orcidlink{0000-0002-7495-6895}\IEEEauthorrefmark{1}\IEEEauthorrefmark{2}%
    }
    \IEEEauthorblockA{
        \IEEEauthorrefmark{1}~\textit{Department of Electrical, Electronic, and Information Engineering, University of Bologna}, Italy \\
        \IEEEauthorrefmark{2}~\textit{Integrated Systems Laboratory, ETH Zurich}, Switzerland \\
        \IEEEauthorrefmark{3}~\textit{Fondazione Chips-IT}, Italy
    }
}
\maketitle

\begin{abstract}
Faults in an AXI4 interconnect can corrupt, misroute, or stall transactions. 
Full triple modular redundancy (TMR) is costly for wide datapaths, whereas 
end-to-end single-error-correcting, double-error-detecting (SECDED) codes 
leave crossbar-generated routing and ordering state unprotected. Combining
both is insufficient: a transient fault after a voter can select a valid 
codeword of the wrong transaction, and decode--modify--re-encode processing 
can re-encode a fault into a valid but incorrect codeword. To our knowledge, relAXI is the first hybrid TMR--ECC AXI4 crossbar that contains single-event upsets (SEUs) and single-event transients (SETs) and prevents SEU accumulation in its control state. It applies SECDED to payload fields and
distributed TMR to crossbar-generated control logic and state, and protects
all identified sites at which the two protection schemes interact (payload multiplexing,
W-route storage, ID modification, enable-gated registers, and response
demultiplexing), so that a single fault is masked, confined to one
correctable codeword bit, or repaired in the next idle cycle. Synthesized in GF12 at a 1\,GHz constraint, relAXI occupies $3.22\times$ the area of the unprotected crossbar, while a TMRG-generated TMR crossbar
(TMRG-AXI) occupies $5.04\times$. relAXI thus needs 36.1\% less area than
TMRG-AXI and reaches 1.45\,GHz. Across $8\times10^{6}$ single-fault injections
at RTL and gate level, neither relAXI nor TMRG-AXI produces a dangerous
outcome, whereas the unprotected crossbar fails in 3.88--4.98\% of
injections, 85.6--98.3\% of them misroutes or timeouts. In two-fault campaigns of $2\times10^{6}$ pairs per design, relAXI produces
no dangerous outcome, whereas TMRG-AXI misroutes transactions when two
replicas of one register bit flip in the same cycle.

\end{abstract}


\section{Introduction}
\label{sec:introduction}

Safety- and mission-critical systems-on-chip (SoCs) integrate processors, accelerators, memories, and peripherals through a shared on-chip interconnect. A transient fault in the interconnect can corrupt or misroute traffic between otherwise healthy IP blocks, violate ordering, or prevent transaction completion~\cite{desio2020axi,desio2020apsoc}, which makes the interconnect a shared point of failure of the entire SoC.

This is particularly critical for AXI4~\cite{amba}, the dominant high-performance memory-mapped SoC interface and an increasingly common transport protocol for large networks-on-chip~\cite{amd_noc}. An AXI4 crossbar is not a passive datapath: it computes and stores address-decode selects, arbitration grants, write-route entries, ordering locks, and flow-control state while buffering transactions in flight. Protecting it therefore requires protecting this control logic and state, not only the datapaths that carry transaction fields.

Full triple modular redundancy (TMR) masks single faults but triplicates the wide datapaths and buffers. End-to-end error-correcting codes (ECC), such as single-error-correcting, double-error-detecting (SECDED) codes, protect payload fields at relatively lower cost, but cannot cover control state that exists only inside the crossbar. Hybrid designs therefore triplicate the control logic and ECC-protect the payload. This combination is not sufficient by itself: wherever triplicated control collapses into one net that selects, stores, or modifies a codeword, a single fault can bypass both schemes. If the three arbitration grants are voted into one multiplexer select, a transient on the voted select forwards the codeword of another manager port; this codeword is valid, so the downstream decoder reports no error, and the fault lies after the voter, so no replica disagrees. Likewise, decode--modify--re-encode processing of an ID in flight re-encodes a transient into a valid but incorrect codeword, and triplicating only the intermediate logic leaves the shared decoder and encoder as single points of failure (SPOFs)~\cite{rollins2010ftmem, rogenmoser2026checker}.

Hybrid TMR--ECC protection has been demonstrated for
APB~\cite{andorno2025socrates} and OBI~\cite{rogenmoser2025relobi}, which
transfer write data together with the address and return responses in order.
AXI4 decouples write data from the write address and completes transactions
independently, so the crossbar must also store the write route of every
outstanding burst, modify IDs in flight to identify the issuing manager port,
and demultiplex responses by ID. With payload multiplexing and enable-gated
registers, this gives five SPOFs at the TMR--ECC interface, and relAXI
eliminates all five by construction: multiplexer selects and write routes
are computed per replica and voted bitwise on the codeword, IDs are modified
by XOR in the codeword domain without decoding, responses are demultiplexed
by triplicated ID decoders, and enable-gated registers and codewords held in address-channel spill
registers are refreshed by voted write-back and in-place correction. Inside the
crossbar, every voter and codec is covered by these mechanisms, so no
standard cell is assumed fault-free and no radiation-hardened cell library is
required.

\begin{table*}[t]
\centering
\caption{Comparison of resilient interconnect and system-level protection approaches.}
\label{tab:sota}
\setlength{\tabcolsep}{2.5pt}
\resizebox{0.95\textwidth}{!}{%
\begin{tabular}{@{}l l l c l l l@{}}
\toprule
\textbf{Work} & \textbf{Protected unit} & \textbf{Protection partition} &
\shortstack{\textbf{AXI4}\\\textbf{semantics}\textsuperscript{e}} &
\textbf{TMR--ECC interface} &
\shortstack{\textbf{Reported}\\\textbf{area}} &
\shortstack{\textbf{Reported}\\\textbf{timing}} \\
\midrule
AXILiteRedundant~\cite{lazaro2024axilite}
& AXI4-Lite interconnect bus
& Coarse-grained TMR
& No
& n/a (uniform TMR)
& n/r
& 0 added cycles\textsuperscript{b} \\

FlooNoC TMR~\cite{wu2026tmrnoc}
& Wide-link NoC router
& Fine-grained TMR
& n/a
& n/a (uniform TMR)
& $7.04\times$\textsuperscript{c}
& n/r \\

APB-RT~\cite{andorno2025socrates}
& APB peripheral bus
& TMR + SECDED
& n/a
& n/r
& n/r
& n/r \\

relOBI~\cite{rogenmoser2025relobi}
& OBI crossbar
& TMR + SECDED
& n/a
& Voted selection; triplicated decode
& $2.6\times$
& +40--75\% delay \\

relOBI-TMRG~\cite{rogenmoser2025relobi}
& OBI crossbar
& Fine-grained TMR
& n/a
& n/a (uniform TMR)
& $4.7\times$
& $+23\%$ delay \\

relCroc~\cite{rogenmoser2026checker}
& OBI-based SoC
& TMR + ECC overlap
& n/a
& Component boundaries
& $2.71\times$\textsuperscript{a}
& n/r \\

XINA AXI NI~\cite{muller2024xina}
& AXI5 NI and packet NoC
& TMR + Hamming ECC
& No
& NI/FIFO boundaries
& $+44$--$63\%$ LUT
& n/r \\

AXI4 monitors~\cite{zhao2025busfi,desio2020axi,desio2020apsoc,
chen2010axichecker,liang2025tmu,zonta2025xray}
& AXI implementations / observers
& Detection only
& No
& Detection only
& n/r
& n/r \\

\midrule
TMRG-AXI
& AXI4 crossbar
& All crossbar logic: TMR
& Yes
& n/a (uniform TMR)
& $5.04\times$
& $+35.1\%$ delay \\

\textbf{relAXI}
& \textbf{AXI4 crossbar}
& \textbf{Payload: SECDED; control: TMR}
& \textbf{Yes}
& \textbf{All five SPOFs}
& \textbf{$3.22\times$}
& \textbf{$+60.7\%$ delay}\textsuperscript{d} \\
\bottomrule
\end{tabular}%
}
\vspace{2pt}
\raggedright

\scriptsize
\textsuperscript{a}~IHP 130\,nm; 
\textsuperscript{b}~Added transaction latency, not critical-path overhead; 
\textsuperscript{c}~TSMC 7\,nm; 
\textsuperscript{d}~AW/AR-registered configuration; other latency modes are available;
\textsuperscript{e}~Indication of whether the protected unit preserves AXI4 transaction semantics end to end; n/a marks units that are not AXI4.
\vspace{-18pt}
\end{table*}

relAXI is protocol-transparent: it preserves standard AXI4 interfaces and
requires no change to attached managers or subordinates. Compared with a
TMRG-generated register-level TMR crossbar (TMRG-AXI), it achieves the same
single-fault tolerance at $0.64\times$ the area, at the cost of a 16\% lower
maximum frequency. We target soft errors, both single-event upsets (SEUs) and
single-event transients (SETs): single-fault campaigns inject one SEU or SET
per execution, and two-fault campaigns inject two SEUs to test fault
accumulation.

This paper makes the following contributions:
\begin{itemize}
 \item To our knowledge, relAXI is the first hybrid TMR--ECC AXI4 crossbar that contains single SEUs and SETs and prevents SEU accumulation in its control state. It SECDED-encodes payload fields end to end and triplicates control logic and state. In GF12, it occupies $3.22\times$ the unprotected area, 36.1\% less than TMRG-AXI ($5.04\times$), and reaches 1.45\,GHz.

  \item  An identification of the five SPOFs at the TMR--ECC interface of an
  AXI4 crossbar, and a mechanism for each that bounds a single fault to one
  masked replica, one correctable codeword bit, or a repair in the next idle
  cycle. In the unprotected crossbar, faults at these sites are dangerous in
  up to 76.7\% of injections, mostly through misroutes and timeouts that
  SECDED cannot detect.

  \item A comprehensive fault-injection evaluation at RTL and gate level. Across
  $8\times10^{6}$ single faults, neither relAXI nor TMRG-AXI (RTL) produces a
  dangerous outcome, against 3.88--4.98\% for the unprotected crossbar. Across
  $2\times10^{6}$ dual-SEU fault injection per design, relAXI again produces none, whereas
  TMRG-AXI misroutes transactions when two replicas of one register bit flip
  in the same cycle.
  
\end{itemize}

\section{Related Work}
\label{sec:related-work}

\subsection{Triplication and Coding}

Fine-grained TMR is the standard defense against soft errors.
TMRG~\cite{kulis2017tmrg} generates triplicated logic and voters from source
annotations; applied to an OBI crossbar, it costs $4.7\times$
area~\cite{rogenmoser2025relobi}. Full TMR of a wide-link NoC router costs
$7.04\times$ area, and only TMR with per-cycle voter feedback avoids failures
under fault accumulation~\cite{wu2026tmrnoc}. Radiation-tolerant processors
and SoCs likewise rely on TMR~\cite{andorno2023radtol,walsemann2023strv},
and TETRISC selects dual, triple, or quadruple modular redundancy per
resilience target~\cite{ulbricht2023tetrisc}. Majority voters are themselves
the weak point of TMR: their SET robustness varies by up to $6\times$ in linear energy transfer (LET)
threshold across designs~\cite{oliveira2022voters}. Radiation-hardening-by-design (RHBD) cells trade area, power, and timing
for reliability \cite{aguiar2019hardening}; foundry-provided hardened
libraries are generally unavailable, requiring technology-specific
development \cite{vaz2018rhbd}. AXILiteRedundant~\cite{lazaro2024axilite}
triplicates AXI4-Lite transactions across three interfaces and votes the responses at system level, without voting inside the crossbar.
Error-correcting and error-detecting codes protect wide links at lower cost than triplication~\cite{bertozzi2005errorcontrol}, and since the encoders and decoders can themselves be upset, where they are placed determines how much protection the code actually provides~\cite{CODES16}. AXI5 parity and poison
signaling~\cite{amba} detect corrupted interface signals, but not a
well-formed transaction delivered to the wrong subordinate or never
completed.

\subsection{Hybrid Interconnect Protection}
Hybrid interconnects triplicate narrow control logic and ECC-protect wide
payload fields. APB-RT applies this partition to APB with byte-level Hamming
SECDED~\cite{andorno2025socrates}. relOBI applies it to an OBI crossbar,
with per-bit-voted multiplexer selects and triplicated decoding of routing
fields, at $2.6\times$ area and +40--75\% critical-path
delay~\cite{rogenmoser2025relobi}, and relCroc extends it to an OBI-based
SoC by overlapping TMR and ECC at component boundaries~\cite{rogenmoser2026checker}.
APB and OBI transfer write data with the address and return responses in
order, so none of these designs stores write routes for ID-less W beats or
modifies IDs in flight. XINA~\cite{muller2024xina, LASCAS25} triplicates the
controllers and Hamming-codes the FIFOs of an AXI5-to-NoC network
interface, after which the NoC routes packets rather than AXI4 transactions.
A related MPSoC interconnect for spacecraft triplicates only FSM state and
ECC-protects payload data, leaving control registers such as buffer
pointers unprotected~\cite{rausch2025mpsoc}.

\subsection{AXI4 Reliability and Monitoring}

Fault-injection and radiation studies identify handshake, multiplexer-select,
and control logic as the vulnerable parts of AXI
interconnects~\cite{desio2020axi,desio2020apsoc,zhao2025busfi}. Protocol
checkers~\cite{chen2010axichecker}, transaction monitors~\cite{liang2025tmu}, online NoC fault checkers~\cite{NoCAlert}, security testing~\cite{zonta2025xray}, and
fault-aware SoCs~\cite{santos2023faultaware} detect and report violations
once they become observable, but do not prevent an internal
crossbar fault from altering a transaction.

In summary, prior work provides uniform or system-level triplication, hybrid
protection for in-order interconnects, packet-level protection after AXI
adaptation, or post-fault detection (Table~\ref{tab:sota}). No single AXI4
crossbar design combines triplicated control and coded payload, eliminates the
SPOFs at their interface, and prevents SEU accumulation.

\section{relAXI Architecture}
\label{sec:architecture}

\definecolor{eccblue}{RGB}{219,234,254}
\definecolor{eccline}{RGB}{30,64,148}
\definecolor{tmrgreen}{RGB}{224,242,232}
\definecolor{tmrline}{RGB}{22,101,63}
\definecolor{crossred}{RGB}{176,64,20}

\newcommand{\incall}[2]{\raisebox{-.25ex}{\begin{tikzpicture}[baseline]
  \node[circle,draw=#1,text=#1,line width=.5pt,font=\bfseries\tiny,
        minimum size=2.8mm,inner sep=0pt]{#2};\end{tikzpicture}}}

\begin{figure*}[t]
\centering
\resizebox{\textwidth}{!}{%
\begin{tikzpicture}[
  x=1mm, y=1mm, >=Latex, line cap=round, line join=round, font=\scriptsize,
  blk/.style   = {draw=black!56, fill=white, rounded corners=1.5pt,
                  line width=.55pt, align=center, inner sep=1.6pt},
  io/.style    = {blk, fill=black!5, text=black!67,
                  text width=13mm, minimum height=18mm},
  codec/.style = {blk, draw=eccline, fill=eccblue!42, text=eccline,
                  text width=8mm, minimum height=23mm},
  ecc/.style   = {blk, draw=eccline, fill=eccblue!42, text=eccline,
                  text width=17mm, minimum height=12mm},
  tmr/.style   = {blk, draw=tmrline, fill=tmrgreen, text=tmrline,
                  text width=17mm, minimum height=7mm},
  flow/.style  = {-{Latex[length=1.7mm,width=1.15mm]}, draw=eccline!65,
                  line width=1.05pt},
  tflow/.style = {{Latex[length=1.5mm,width=1mm]}-{Latex[length=1.5mm,width=1mm]},
                  draw=tmrline!60, line width=.7pt,
                  dash pattern=on 1.6mm off .9mm},
  ch/.style    = {-{Latex[length=1.4mm,width=1mm]}, draw=black!55, line width=.7pt},
  chd/.style   = {{Latex[length=1.3mm,width=.9mm]}-{Latex[length=1.3mm,width=.9mm]},
                  draw=black!55, line width=.6pt, dash pattern=on 1.2mm off .8mm},
  stub/.style  = {draw=eccline!65, line width=.8pt},
  jump/.style  = {stub, preaction={draw, line width=2.4pt, white}},
  cross/.style = {-{Latex[length=1.7mm,width=1.2mm]}, draw=crossred, line width=1.2pt},
  call/.style  = {circle, draw=crossred, fill=white, text=crossred,
                  line width=.6pt, font=\bfseries\tiny,
                  minimum size=3.2mm, inner sep=0pt},
  note/.style  = {font=\tiny, text=black!60, align=center},
  lane/.style  = {font=\tiny, align=center, fill=white, inner sep=1pt},
]

\filldraw[fill=tmrgreen!55, draw=tmrline, line width=.55pt,
          rounded corners=1.5pt] (42,1.5) rectangle (156,16.5);
\filldraw[fill=eccblue!22, draw=eccline!70, line width=.55pt,
          rounded corners=1.5pt] (42,-25.5) rectangle (156,-0.5);
\draw[draw=black!45, fill=none, rounded corners=1.5pt, line width=.55pt]
     (39,-27.5) rectangle (159,18.5);
\node[lane, text=black!55, anchor=west] at (41,18.5) {relAXI crossbar (evaluated unit)};

\node[note, text=tmrline, text width=108mm] at (99,13.5)
     {address decode, arbitration, ordering locks, per-ID counters,
      FIFO pointers, flow control};
\node[tmr] at (53,6.5)  (sel)   {payload mux\\[-1.5pt]\tiny one per replica};
\node[tmr] at (75,6.5)  (grant) {AW grant\\[-1.5pt]\tiny write arbitration};
\node[tmr] at (119,6.5) (rrt)   {demux select\\[-1.5pt]\tiny B and R};
\node[tmr, text width=20mm] at (142,6.5) (wb)
     {voted write-back\\[-1.5pt]\tiny enable-gated registers};
\node[call] at (wb.north east) {4};

\node[ecc] at (53,-7)  (vote) {bitwise\\payload vote\\[-1.5pt]\tiny W, B, R};
\node[ecc] at (75,-7)  (wq)   {W-route storage\\[-1.5pt]\tiny vote before store};
\node[ecc] at (97,-7)  (idx)  {ID modification\\[-1.5pt]\tiny codeword XOR};
\node[ecc] at (119,-7) (rsel) {response demux\\[-1.5pt]\tiny triplicated ID decode};
\node[call] at (idx.north east) {3};

\draw[cross] (sel.south)   -- (vote.north);
\draw[cross] (grant.south) -- (wq.north);
\draw[cross] (rsel.north)  -- (rrt.south);
\node[call] at (57.5,0.5)  {1};
\node[call] at (79.5,0.5)  {2};
\node[call] at (123.5,0.5) {5};

\node[io]    at (8,-12)   (mgr)  {AXI4\\manager};
\node[codec] at (32,-12)  (menc) {relAXI\\enc.};
\node[codec] at (166,-12) (sdec) {relAXI\\dec.};
\node[io]    at (190,-12) (sub)  {AXI4\\subordinate};
\node[note, anchor=north] at (32,-24.5)  {one per\\manager port};
\node[note, anchor=north] at (166,-24.5) {one per\\subordinate port};

\foreach \xa/\xb in {15/27.5, 170.5/183}{
  \draw[ch]  (\xa,-6.5)  -- (\xb,-6.5);
  \draw[ch]  (\xb,-12)   -- (\xa,-12);
  \draw[chd] (\xa,-17.5) -- (\xb,-17.5);
}
\node[lane, text=black!60, anchor=south] at (21,-6.3)    {AW, AR, W};
\node[lane, text=black!60, anchor=south] at (21,-11.8)   {B, R};
\node[lane, text=black!60, anchor=south] at (21,-17.3)   {VALID/READY};
\node[lane, text=black!60, anchor=south] at (176.5,-6.3) {AW, AR, W};
\node[lane, text=black!60, anchor=south] at (176.5,-11.8){B, R};
\node[lane, text=black!60, anchor=south] at (176.5,-17.3){VALID/READY};

\draw[flow]  (36.2,-15.5)  -- (161.8,-15.5);
\draw[tflow] (36.2,-19)    -- (161.8,-19);
\draw[flow]  (161.8,-22.5) -- (36.2,-22.5);

\draw[stub] (49,-13)  -- (49,-15.5);
\draw[jump] (57,-13)  -- (57,-22.5);
\draw[stub] (75,-13)  -- (75,-15.5);
\draw[stub] (93,-13)  -- (93,-15.5);
\draw[jump] (101,-13) -- (101,-22.5);
\draw[jump] (119,-13) -- (119,-22.5);

\node[lane, text=eccline] at (66,-15.5)  {SECDED AW / AR / W fields};
\node[lane, text=tmrline] at (140,-19)   {$3\times$ handshake and \texttt{WLAST} / \texttt{RLAST}};
\node[lane, text=eccline] at (66,-22.5)  {SECDED B / R fields};

\node[font=\scriptsize, text=black!65] at (99,-30)
     {\textcolor{eccline!65}{\rule{3.2mm}{1.1mm}}~SECDED-protected payload
      \qquad
      \textcolor{tmrline}{\rule{3.2mm}{1.1mm}}~triplicated control
      \qquad
      \textcolor{crossred}{\rule{3.2mm}{1.1mm}}~SPOF site};
\end{tikzpicture}}
\caption{relAXI architecture. relAXI enc/dec convert the standard
AXI4 interface into coded payload and triplicated handshakes inside the
crossbar. At \protect\circled{1}, \protect\circled{2}, and \protect\circled{5},
control acts on payload; \protect\circled{3} modifies a codeword;
\protect\circled{4} repairs enable-gated registers.}
\label{fig:architecture}
\vspace{-15pt}
\end{figure*}
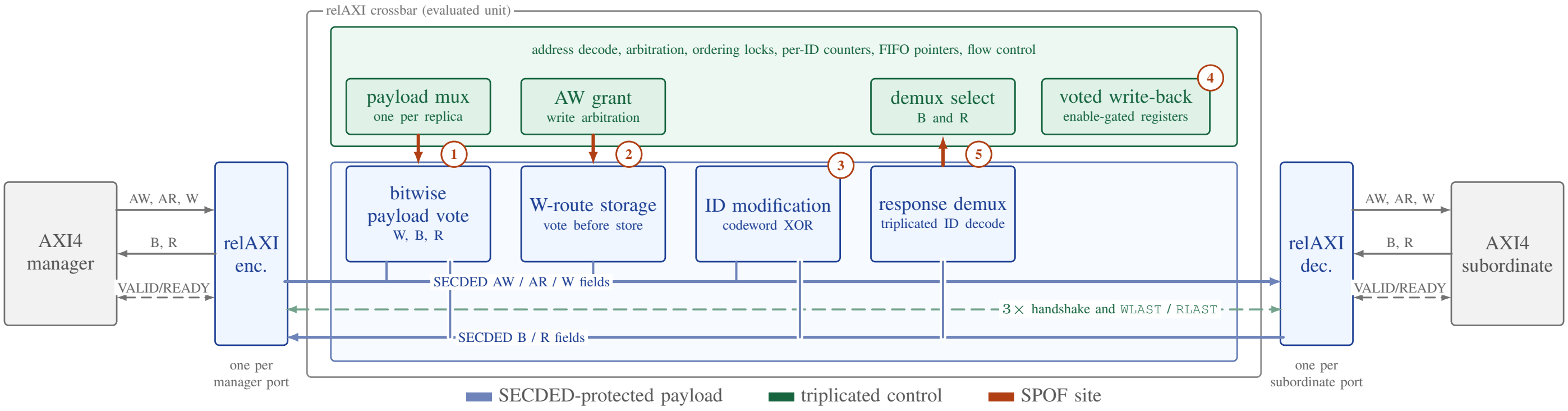

To protect every site inside an AXI4 crossbar against a single soft error, relAXI SECDED-protects the payload fields, triplicates the control logic and
state, and eliminates the single points of failure (SPOFs) at the five sites
where the two schemes interact (Fig.~\ref{fig:architecture}).

\subsection{Protection Partition}
\label{sec:partition}

relAXI hardens an open-source AXI4 crossbar~\cite{kurth2022axi} without
changing its AXI4 interfaces. A relAXI encoder at each manager port and a
relAXI decoder at each subordinate port convert between unprotected AXI4
outside the crossbar and protected signals inside it. On AW, W, and AR, the
encoder SECDED-encodes every payload field entering the crossbar and the
decoder corrects it before it reaches the subordinate; on B and R, the roles
are reversed. Both also drive three copies of VALID, READY, WLAST, and RLAST
into the crossbar and majority-vote the three copies they receive.

relAXI partitions the crossbar signals by where they originate.
\emph{Payload fields} are driven by a manager and delivered to a subordinate,
or the reverse on B and R, and the crossbar forwards rather than computes
them, so one Hsiao SECDED codeword per field protects them end to end: one for
the ID, one for the address, one for each data word, and one for the remaining
attributes of the channel (AW/AR: burst length, size and type, lock, cache,
protection, QoS, region, and user; W: strobe and user; B/R: response and
user). The ID is the only payload field the crossbar modifies in flight
(\circled{3}). \emph{Control signals and state}, namely the address decoders,
the arbiters and their priority registers, the W-route FIFOs, the AW/AR valid
locks, the per-ID counters, the FIFO pointers, and the handshake logic, are
computed inside the crossbar, so no manager or subordinate can encode them and
relAXI triplicates them instead. Cost follows the same split: address and data
are wide and dominate the crossbar area, where coding is cheaper than
triplication, whereas control is narrow, so triplicating it adds little area.
The objective is transaction correctness which means that every transaction completes at its
reference destination with its reference ID association and payload; a valid
codeword or replica agreement alone does not guarantee it.

\subsection{Single Points of Failure at the TMR--ECC Interface}
\label{sec:spof}

SECDED checks whether a codeword is intact, not whether it belongs to the
transaction that receives it; a voter checks whether three replicas agree, not
whether the single net it drives, or an input all three replicas share, is
correct. Where triplicated control collapses into one net that selects,
stores, or modifies a codeword, such as a voted select, a shared decoder, or
one stored copy read by all replicas, a single fault falls in both blind spots
and alters a transaction undetected.

We identify five such sites in an AXI4 crossbar, and relAXI bounds a single
fault at each to one masked replica, one SECDED-correctable codeword bit, or a
repair in the next idle cycle. At \circled{1}, payload multiplexing, an
arbitration grant selects which manager port's codeword a subordinate port
forwards. At \circled{2}, W-route storage, the grant of an AW beat is stored
and read back for every later ID-less W beat, so a fault in the stored route
misdirects the rest of the burst. At \circled{3}, ID modification, the
crossbar changes the ID codeword itself. At \circled{4}, enable-gated
registers, an SEU masked in one replica persists until the next functional
update, after which one more fault in either correct replica defeats the vote.
At \circled{5}, response demultiplexing, the index decoded from a response ID
selects the manager port that accepts the response. Sites \circled{1} and
\circled{5} generalize per-bit selection and triplicated decoding, known from
in-order interconnects~\cite{rogenmoser2025relobi}, to AXI4 arbitration and
ID-routed responses; \circled{2} and \circled{3} exist only because AXI4
transfers W beats without an ID and completes transactions out of order, and
\circled{4} extends voted write-back to held codewords.

\subsection{Containment Mechanisms}
\label{sec:mechanisms}

\noindent\textbf{Payload multiplexing (\circled{1}).} A hybrid crossbar with a
single coded datapath votes the three arbiter grant signals into one select that
drives one wide multiplexer. A transient on that select, or in the select
decoder shared by all bits, forwards the codeword of another manager port,
which the subordinate-port decoder accepts as valid
(Fig.~\ref{fig:voting-shared}); a hardened voter cell would move the problem
into the cell library and leave the same single select. In relAXI, each
arbiter replica drives its own multiplexer, and a bitwise voter takes output
bit $k$ as the majority of bit $k$ of the three candidate codewords
(Fig.~\ref{fig:voting-relaxi}). A fault in one arbiter or multiplexer corrupts
one candidate, which the vote masks; a fault in one voter slice corrupts one
output bit, which the subordinate-port decoder corrects. The same construction
arbitrates the B and R candidates returned to a manager port.

\noindent\textbf{W-route storage (\circled{2}).} At each subordinate port, an
arbiter grants one manager port per AW beat, but the W beats of that burst
carry no ID, so the subordinate port must store the granted manager port until
WLAST. The original crossbar reads this route from the port bits prepended to
the buffered AW ID, logic that a hybrid design inherits. The AW ID is one
codeword in one buffer, and its decoder sits past this point, at the
subordinate port: all three replicas of the W-select logic read the same
uncorrected bits, so one bit flip makes all three select the same wrong
manager port. No voter disagrees, and the forwarded beats are valid codewords,
so the subordinate receives the write data of another transaction for the rest
of the burst.

 \definecolor{eccblue}{RGB}{219,234,254}
\definecolor{eccline}{RGB}{30,64,148}
\definecolor{tmrgreen}{RGB}{224,242,232}
\definecolor{tmrline}{RGB}{22,101,63}
\definecolor{crossred}{RGB}{176,64,20}

\tikzset{
  fig2/.style  = {x=1mm, y=1mm, >=Latex, line cap=round, line join=round,
                  font=\scriptsize},
  tmr/.style   = {draw=tmrline, fill=tmrgreen, text=tmrline, rounded corners=1pt,
                  line width=.5pt, align=center, inner sep=1pt},
  ecc/.style   = {draw=eccline, fill=eccblue, text=eccline, rounded corners=1pt,
                  line width=.5pt, align=center, inner sep=1pt},
  sig/.style   = {draw=black!62, line width=.5pt, ->},
  cwsig/.style = {draw=eccline!80, line width=.5pt, ->},
  ctl/.style   = {draw=tmrline!85, line width=.5pt, ->},
  lbl/.style   = {font=\fontsize{6}{7}\selectfont, text=black!58, inner sep=1pt},
  cwlbl/.style = {font=\fontsize{6}{7}\selectfont, text=eccline!85, inner sep=.6pt},
  bad/.style   = {font=\fontsize{6}{7}\selectfont, text=crossred, align=center, inner sep=1pt},
}
\newcommand{\faultat}[2]{%
  \fill[crossred] (#1,#2) circle (.8);
  \draw[white, line width=.4pt] (#1-.42,#2-.42) -- (#1+.42,#2+.42)
                                (#1-.42,#2+.42) -- (#1+.42,#2-.42);}

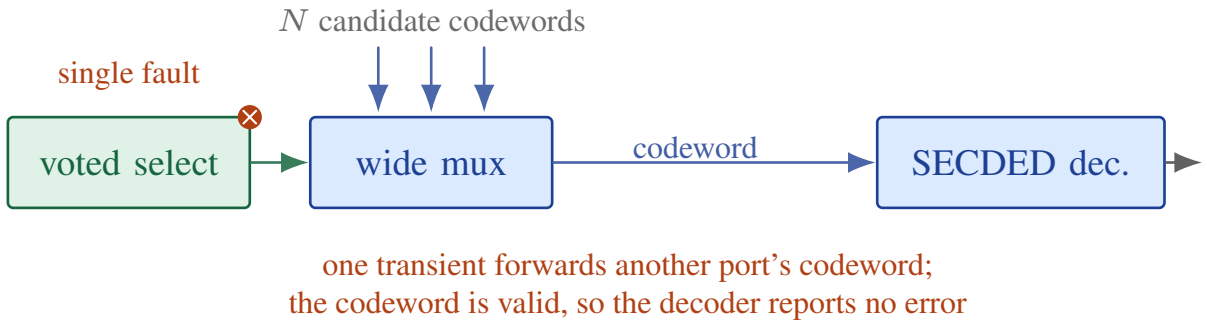
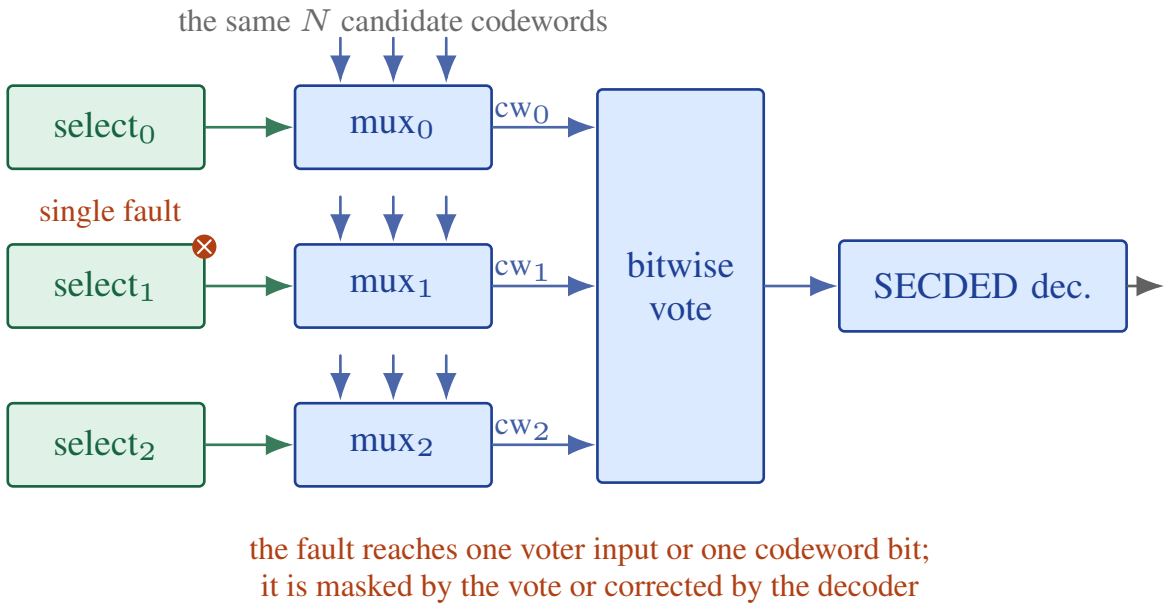
\begin{figure}[t]
\centering
\begin{subfigure}{\columnwidth}
\centering
\begin{tikzpicture}[fig2]
  \node[lbl] at (30,23.4) {$N$ candidate codewords};
  \foreach \x in {26.5,30,33.5}{\draw[cwsig] (\x,21.6) -- (\x,17.3);}
  \node[tmr, minimum width=16mm, minimum height=6mm] (sel) at (10,14) {voted select};
  \faultat{18}{17}
  \node[bad, anchor=south] at (10,18.4) {single fault};
  \node[ecc, minimum width=16mm, minimum height=6mm] (mux) at (30,14) {wide mux};
  \draw[ctl] (sel.east) -- (mux.west);
  \node[ecc, minimum width=19mm, minimum height=6mm] (dec) at (69,14) {SECDED dec.};
  \draw[cwsig] (mux.east) -- node[cwlbl,above,pos=.44] {codeword} (dec.west);
  \draw[sig] (dec.east) -- (81,14);
  \node[bad, anchor=north] at (43,8.4)
    {one transient forwards another port's codeword;\\
     the codeword is valid, so the decoder reports no error};
\end{tikzpicture}
\caption{Voted select, shared multiplexer.}
\label{fig:voting-shared}
\end{subfigure}

\vspace{1.5mm}

\begin{subfigure}{\columnwidth}
\centering
\begin{tikzpicture}[fig2]
  \node[lbl] at (30,31.6) {the same $N$ candidate codewords};
  \foreach \i/\y in {0/24.5, 1/14, 2/3.5}{
    \node[tmr, minimum width=13mm, minimum height=5.5mm] (s\i) at (11,\y)
      {select$_\i$};
    \node[ecc, minimum width=13mm, minimum height=5.5mm] (m\i) at (30,\y)
      {mux$_\i$};
    \draw[ctl] (s\i.east) -- (m\i.west);
    \foreach \x in {26.5,30,33.5}{\draw[cwsig] (\x,\y+5.9) -- (\x,\y+2.9);}
  }
  \faultat{17.5}{16.6}
  \node[bad, anchor=south east] at (16.4,17.4) {single fault};
  \node[ecc, minimum width=11mm, minimum height=26mm] (vote) at (49,14)
    {bitwise\\ vote};
  \foreach \i/\y in {0/24.5, 1/14, 2/3.5}{
    \draw[cwsig] (m\i.east) -- node[cwlbl,above,pos=.3] {cw$_\i$} (43.4,\y);}
  \node[ecc, minimum width=19mm, minimum height=6mm] (dec) at (69,14) {SECDED dec.};
  \draw[cwsig] (vote.east) -- (dec.west);
  \draw[sig] (dec.east) -- (81,14);
  \node[bad, anchor=north] at (43,-2.2)
    {the fault reaches one voter input or one codeword bit;\\
     it is masked by the vote or corrected by the decoder};
\end{tikzpicture}
\caption{relAXI: triplicated multiplexers, bitwise vote.}
\label{fig:voting-relaxi}
\end{subfigure}
\caption{Payload multiplexing~\protect\circled{1}: (a)~a shared voted select is a SPOF; (b)~relAXI removes it with triplicated multiplexers and a bitwise vote.}
\label{fig:voting}
\vspace{-8pt}
\end{figure}

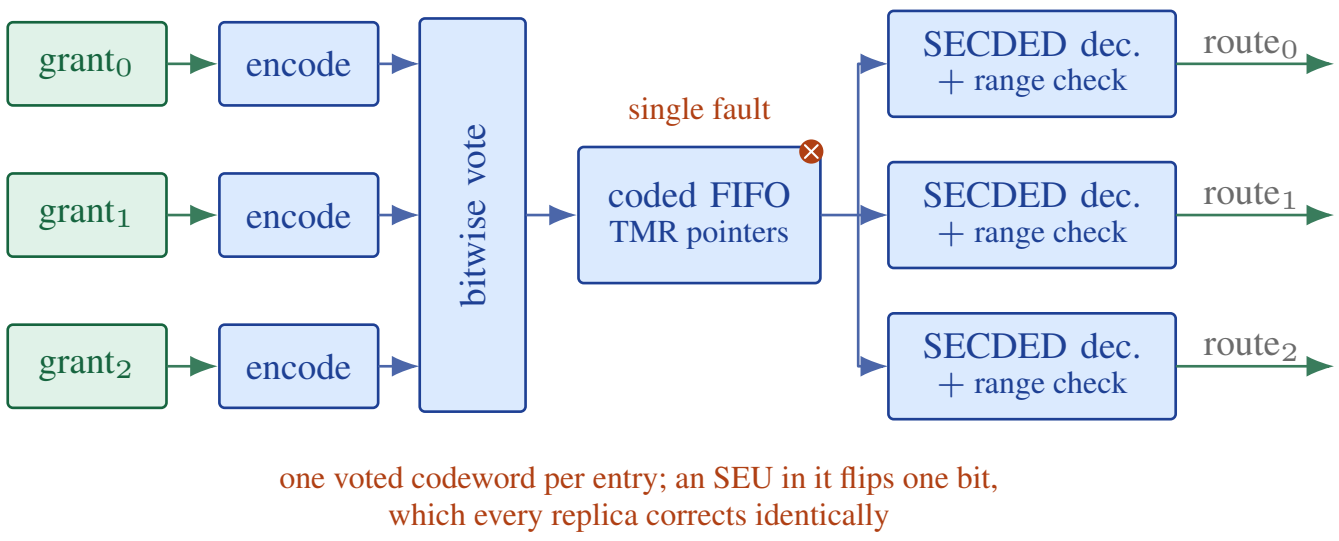
\begin{figure}[t]
\centering
\begin{tikzpicture}[fig2]
  \foreach \i/\y in {0/24, 1/14, 2/4}{
    \node[tmr, minimum width=10.5mm, minimum height=5.5mm] (g\i) at (5.5,\y)
      {grant$_\i$};
    \node[ecc, minimum width=10.5mm, minimum height=5.5mm] (e\i) at (19.5,\y)
      {encode};
    \draw[ctl] (g\i.east) -- (e\i.west);
    \draw[cwsig] (e\i.east) -- (27.5,\y);
  }
  \node[ecc, minimum width=7mm, minimum height=26mm] (vote) at (31,14)
    {\rotatebox{90}{bitwise vote}};
  \node[ecc, minimum width=16mm, minimum height=9mm] (q) at (46,14)
    {coded FIFO\\[-1.5pt]{\fontsize{6}{7}\selectfont TMR pointers}};
  \draw[cwsig] (vote.east) -- (q.west);
  \faultat{53.4}{18.2}
  \node[bad, anchor=south] at (46,19.5) {single fault};
  \draw[cwsig,-] (q.east) -- (56.5,14);
  \foreach \i/\y in {0/24, 1/14, 2/4}{
    \node[ecc, minimum width=19mm, minimum height=7mm] (d\i) at (68,\y)
      {SECDED dec.\\[-1.5pt]{\fontsize{6}{7}\selectfont $+$ range check}};
    \draw[cwsig] (56.5,14) |- (58.5,\y);
    \draw[ctl] (d\i.east) -- node[font=\scriptsize, text=black!58, above, inner sep=.8pt, pos=.48] {route$_\i$} (88,\y);
  }
  \node[bad, anchor=north] at (42,-2.2)
    {one voted codeword per entry; an SEU in it flips one bit,\\
     which every replica corrects identically};
\end{tikzpicture}
\caption{Vote-before-store W-route FIFO~\protect\circled{2}: per-replica encode, bitwise vote, one stored codeword, per-replica decode.}
\label{fig:wroute}
\vspace{-15pt}
\end{figure}

relAXI therefore derives the route from the triplicated AW grant, not from the
ID, and protects it while stored. A SECDED-protected FIFO would correct a bit
flip in a stored route but not detect a wrong route written by a faulty
replica, so relAXI votes before storage: each arbiter replica Hsiao-encodes
its own grant, a bitwise voter combines the three codewords, and the FIFO
holds one voted codeword per entry (Fig.~\ref{fig:wroute}).
\textit{Encoding before voting is essential}: voting the raw grants and
encoding afterwards would store a wrong but valid route codeword that no
replica detects, whereas a fault in one slice of a codeword voter flips one
stored bit, which every replica corrects. Storing three raw copies instead
would triple the FIFO and require per-entry write-back (\circled{4}). Each
replica range-checks its decoded route before driving its own multiplexer
select, and the route is never re-encoded, so no fault on it leaves the
crossbar as a codeword. FIFO pointers use the voted write-back of \circled{4}.

\noindent\textbf{ID modification (\circled{3}).} Managers may issue equal IDs,
so the crossbar prepends the granted manager-port index to each AW and AR ID,
which keeps transactions distinct at a subordinate and records the origin that
\circled{5} uses. The ID is SECDED-encoded at the manager port and decoded at
the subordinate port, so these bits must be inserted without breaking the
codeword. Decoding, modifying, and re-encoding would leave the ID unprotected
between decoder and encoder, where a transient is re-encoded into the valid
codeword of another transaction; triplicating that logic only shortens the
interval, because its final voter still drives one encoder. 

relAXI instead XORs the ID codeword with a per-port constant codeword that holds the port
index in the prepended bits and zeros elsewhere. The Hsiao code is linear, so
the result is the codeword of the modified ID, obtained without decoding, and
the subordinate-port decoder checks it like any other field. The XOR is
self-inverse, so the same constant strips the index from each B and R ID,
where a nonzero residue is reported as an error. Each output bit is driven by
one two-input XOR, so a transient corrupts one codeword bit at most.

\noindent\textbf{Enable-gated registers (\circled{4}).} A voter masks a
divergent replica at its output, but the register behind it keeps the flipped
bit until it is written again. A register whose write enable is a protocol
event, such as an AW/AR valid lock held during backpressure or a per-ID counter
updated on ID reuse, recirculates its value between two such events, so an SEU
in one replica persists and leaves two correct replicas for the next fault.
relAXI replaces that recirculation path: the three register outputs are
cross-wired, and each replica writes their local majority back into its own
register, which overwrites a flipped replica in the next cycle without a
functional update. The write-back is per replica, because one shared voter
driving all three registers would write the same wrong value into all three on
a single fault. Functional updates keep their protocol semantics, since only
the recirculation path changes. A codeword held in an address-channel spill
register is not overwritten while the channel stalls, so in every cycle
without a new transfer it is rewritten with only its syndrome-indicated bit
flipped; a double error stays detectable, and a fault in the corrector alters
one bit at most. Payload codewords in the W, B, and R buffers are overwritten
by traffic instead; two flips accumulating in one held codeword yield a double
error that SECDED detects rather than miscorrects.
 
\begin{table*}[t]
\caption{Single-fault injection outcomes (\% of injections).}
\label{tab:outcomes}
\centering
\begin{threeparttable}
\footnotesize
\renewcommand{\arraystretch}{0.90}
\begin{tabular*}{\textwidth}{@{\extracolsep{\fill}}ll rrrrrrrrr@{}}
\toprule
& &
\multicolumn{3}{c}{\textbf{Correct transaction behavior}} &
\multicolumn{1}{c}{\textbf{Interface}} &
\multicolumn{3}{c}{\textbf{Incorrect transaction behavior}} &
\multicolumn{2}{c}{\textbf{Not counted}} \\
\cmidrule(lr){3-5}
\cmidrule(lr){6-6}
\cmidrule(lr){7-9}
\cmidrule(l){10-11}
\textbf{Design} & \textbf{Level} &
\textbf{Masked} &
\textbf{Corrected\tnote{1}} &
\textbf{Uncorr.\tnote{2}} &
\textbf{Deviation\tnote{3}} &
\textbf{Misroute} &
\textbf{Timeout} &
\textbf{Data cor.} &
\textbf{UU} &
\textbf{NO} \\
\midrule
Baseline & FLOP & 65.47 & -- & -- & 7.07 & 3.34 & 0.51 & 0.51 & 0.00 & 23.09 \\
Baseline & PORT & 87.17 & -- & -- & 7.30 & 3.86 & 0.40 & 0.72 & 0.12 & 0.43 \\
Baseline & PRIM & 59.68 & -- & -- & 11.73 & 3.19 & 0.63 & 0.06 & 0.06 & 24.65 \\
\midrule
TMRG-AXI & FLOP & 0.00 & 100.00 & -- & 0.00 & 0.00 & 0.00 & 0.00 & 0.00 & 0.00 \\
TMRG-AXI & PORT & 71.62 & 21.06 & -- & 0.00 & 0.00 & 0.00 & 0.00 & 2.15 & 5.16 \\
\midrule
relAXI & FLOP & 65.46 & 11.50 & 0.00 & 0.00 & 0.00 & 0.00 & 0.00 & 0.00 & 23.04 \\
relAXI & PORT & 42.20 & 46.47 & 0.05 & 0.00 & 0.00 & 0.00 & 0.00 & 9.46 & 1.82 \\
relAXI & PRIM & 44.23 & 32.62 & 0.07 & 0.00 & 0.00 & 0.00 & 0.00 & 3.64 & 19.43 \\
\bottomrule
\end{tabular*}
\vspace{1.5pt}
\begin{tablenotes}[para,flushleft]\scriptsize
\item[1] For TMRG-AXI: a voter disagreement, not a SECDED correction.
\item[2] Fault on the status indicator only, not incorrect behavior.
\item[3] A port signal differs from the reference; all transactions complete
correctly.
\item[] TMRG-AXI \texttt{PRIM} not run: exceeds available simulation time. Faults Synopsys-Z01X did
not inject are excluded. \texttt{UU} untestable, \texttt{NO} unobserved.
\end{tablenotes}
\end{threeparttable}
\vspace{-15pt}
\end{table*}

\noindent\textbf{Response demultiplexing (\circled{5}).} A subordinate returns
each B and R beat with the ID it received, so the prepended port index is the
only record of the issuing manager port; unlike the request path, the return
path holds no triplicated copy of it. Decoding the ID once and voting the
resulting index would reproduce \circled{1} on the response path, with one
uncoded select behind the last voter. relAXI therefore triplicates the return
path from the codeword onwards: each replica decodes the ID, extracts the port
index, range-checks it, and drives its own demultiplexer select. All three
decoders correct a single-bit ID error identically, whereas a fault in one
decoder stays in its replica. The response VALID of each manager port is the
per-replica conjunction of index match, range check, and uncorrectable-error
flag, so a fault on one decoded index asserts VALID on one replica only, which
the voted handshake at the manager port rejects.

\section{Evaluation}
\label{sec:results}

\subsection{Experimental Setup}

We evaluate a $10\times10$ crossbar with 64-bit data and 32-bit addresses in
three implementations: the unprotected baseline, relAXI, and TMRG-AXI, which
triplicates the complete crossbar and inserts a majority voter after every
register. The port encoders and decoders of relAXI are excluded from
injection and from the reported area, because they belong to the attached
managers and subordinates and are protected with them. All three designs
execute the same fixed-seed workload of 51,833 legal transactions with
randomized manager--subordinate pairs, burst lengths, transfer sizes, IDs, and backpressure. A single workload keeps the three campaigns directly comparable; other traffic mixes may shift per-site rates.

Fault campaigns run on Synopsys VC Z01X~\cite{vcz01x}, which compares each faulty execution against a fault-free run under identical stimulus. Each
single-fault campaign injects $10^6$ faults into the crossbar, each at a
random post-reset cycle. Campaigns are statistical, not exhaustive: each fault samples a site and a cycle at random. A FLOP fault inverts an RTL register output and holds until the register is written again, which models an SEU; a PORT fault on an RTL module-boundary net
and a PRIM fault at a GF12 standard-cell pin are one-cycle toggles, long
enough to be clocked into every affected register, which model SETs. We restrict the fault model to SEUs and SETs, which TMR and SECDED are designed to mask; a permanent fault would persistently consume a replica or code bit and calls for detection and repair, outside the scope of this work.

An execution is correct when every transaction completes at its addressed
subordinate with the reference ID association and payload. A deviation alters
an interface trace, for instance by delaying a transfer, while every
transaction still completes correctly; misroutes, timeouts, and payload
corruption are dangerous.

We first measure baseline endpoint vulnerability and site-level exposure,
then test single-fault containment and two-SEU accumulation in both relAXI
and TMRG-AXI, and finally compare their area and timing.

\begin{table}[t]
\caption{Two-fault injection outcomes}
\label{tab:twofault}
\centering\footnotesize
\setlength{\tabcolsep}{4pt}
\renewcommand{\arraystretch}{1.05}
\begin{tabular}{@{}llrrrr@{}}
\toprule
Design & $\Delta t$ & Corrected & Uncorr. & Deviation & Dangerous \\
\midrule
relAXI   & $0$       & 21.63\%    & 1  & 0 & 0 \\
relAXI   & $[0,999]$ & 22.20\%    & 0  & 0 & 0 \\
TMRG-AXI & $0$       & $>99.99$\% & -- & 2 & 1 (misroute) \\
TMRG-AXI & $[0,999]$ & 100\%      & -- & 0 & 0 \\
\bottomrule
\end{tabular}

\vspace{2pt}\raggedright\scriptsize
All remaining pairs are masked. Uncorr.: uncorrectable SECDED indication;
TMRG-AXI carries no code.
\vspace{-12pt}
\end{table}

\subsection{Single-Fault Injection}
\label{sec:eval:single}
 
\paragraph{Baseline vulnerability}
The unprotected crossbar is dangerous in 3.88--4.98\% of injections across the
three site classes. Misroutes and timeouts account for 85.6--98.3\% of these
outcomes and data corruption for at most 14.4\%: the dominant failures deliver
a transaction to the wrong subordinate or never deliver it, and both leave
every payload field a valid codeword, so an end-to-end code raises no
syndrome.
 
\begin{figure}[t]
\centering
\includegraphics[width=\columnwidth]{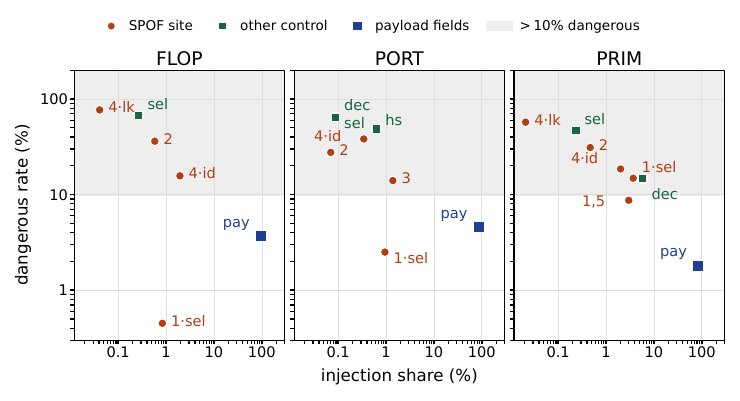}
\vspace{-18pt}
\caption{Per-site dangerous rate against injection share in the unprotected
crossbar {\scriptsize(keys as in Table~\ref{tab:sites}).}}
\label{fig:vulnerability}
\vspace{-10pt}
\end{figure}

Fig.~\ref{fig:vulnerability} shows why uniform protection is inefficient.
Control logic and state occupy the upper left of every panel, with a high
per-site dangerous rate over few sites, and payload fields the lower right. At
\texttt{FLOP} level, payload fields hold 94.8\% of the sites at a 3.7\%
dangerous rate and cause 81.4\% of the dangerous outcomes, whereas the AW/AR
valid locks, the select registers, and the stored W routes reach per-site
rates 10--20$\times$ higher on the remaining 5.2\%. Triplicating the payload
fields would therefore dominate the area while addressing the lower per-site
rate, and coding alone would leave the control state unprotected. The same
contrast holds across one module boundary, where handshake signals are
dangerous in 48.6\% of their \texttt{PORT} injections against 1.3\% for the
coded channel fields crossing that boundary, with no data corruption. This
measurement is the basis of the partition of \S\ref{sec:partition}.

\paragraph{SPOF vulnerability}
Table~\ref{tab:sites} reports  each site's baseline dangerous rate and relAXI corrected rate; relAXI produces no dangerous outcome at any shown site or class.
Every site reaches 8.7--76.7\% at its most exposed class, against
1.8--4.6\% for payload fields at any class, so the sites are among the
most vulnerable structures of the design.
Misroutes and timeouts constitute 95.6--100\% of their dangerous outcomes,
exactly the two classes a hybrid design misses: the delivered transaction
is a valid codeword, and once control is triplicated, the signal that
misdirects it is one net behind the last voter.
  
\paragraph{Containment} 
Neither relAXI nor TMRG-AXI misroutes, stalls, or corrupts a transaction
(Table~\ref{tab:outcomes}), and faults do reach the SPOF sites: at FLOP level,
every site that holds triplicated registers reports a correction in 79--100\%
of its injections. At FLOP level, the baseline has 11.43\% endpoint-visible outcomes
(7.07\% deviation and 4.36\% dangerous), while relAXI reports 11.50\%
corrected outcomes. Thus relAXI corrects nearly the same fault population
that is endpoint-visible in the baseline rather than masking more of it. Payload fields report almost no in-crossbar
correction at FLOP level (0.5\%), because the port decoders correct them, and
ID modification is a stateless XOR with no decoder. SETs in the combinational
arbiter tree, dangerous in 14.8\% of baseline \texttt{PRIM} injections, are
corrected in 17.4\% of relAXI's and otherwise logically masked, none
dangerous.

\subsection{Two-Fault Injection}
\label{sec:eval:multi}
To test whether a masked fault can combine with a later one, we inject exactly
two \texttt{FLOP} faults per execution into relAXI and TMRG-AXI, in two
experiments of $10^6$ pairs per design: both faults in the same cycle but in
different registers, and both at independent cycles within a randomly selected
1000-cycle window (Table~\ref{tab:twofault}). Both sites are drawn uniformly over all register bits, buffered payload codewords included.

relAXI produces no dangerous outcome in either experiment, which bounds its
dangerous rate below $4.6\times10^{-6}$ per pair in each experiment at 99\%
confidence. Within the window, every pair is masked or corrected with no
uncorrectable flag, so no accumulation is observed. The one uncorrectable flag
in the same-cycle experiment is a double error in one stored codeword, which
SECDED detects while the transaction completes correctly. TMRG-AXI corrects
every pair within the window, but in the same-cycle experiment one pair hits
two replicas of one buffered AR address bit: the voter outvotes the single
correct replica and the transaction is misrouted. In relAXI's triplicated
state the same coincidence would defeat the voters; relAXI holds this field as
a codeword, where the double fault is detected instead of miscorrected.
 
\subsection{Cost and Timing}
\label{sec:eval:cost}

The three designs are synthesized in GlobalFoundries' 12\,nm FinFET process
(GF12) at a common 1\,GHz constraint, which all of them meet
(Table~\ref{tab:cost}). relAXI occupies $3.22\times$ the baseline area against
$5.04\times$ for TMRG-AXI, 36.1\% less, so its containment costs $0.64\times$
the area of uniform triplication. Timing orders the two the other way:
$f_\mathrm{max}$ drops by 26.0\% for TMRG-AXI and by 37.8\% for relAXI.
TMRG-AXI adds one voter to every register-to-register path and otherwise keeps
the original logic depth, whereas relAXI places SECDED encoding, replica-local
selection, bitwise voting, and syndrome decoding in series on the W, B, and R
datapaths, which are combinational end to end in the evaluated configuration.
Registering W, B, and R breaks this path at one cycle of payload latency per
channel, which we do not evaluate here. At 1.45\,GHz in the SSPG corner,
relAXI exceeds the 1\,GHz target by 45\%.

\begin{table}[t]
\caption{SPOF and critical sites under fault injection.}
\label{tab:sites}
\centering\footnotesize
\setlength{\tabcolsep}{3pt}
\renewcommand{\arraystretch}{1.02}
\begin{tabular}{@{}l l r r r r r r@{}}
\toprule
& & \multicolumn{3}{c}{\textbf{Baseline dangerous}}
  & \multicolumn{3}{c}{\textbf{relAXI corrected}} \\
\cmidrule(lr){3-5}\cmidrule(l){6-8}
\textbf{Site} & \textbf{Key} &
\textbf{FL} & \textbf{PO} & \textbf{PR} &
\textbf{FL} & \textbf{PO} & \textbf{PR} \\
\midrule
\circled{1} arbiter grant           & \texttt{1·sel} &  0.5 &  2.5 & 14.8 & 99.7 &  5.6 & 17.4 \\
\circled{1} payload multiplexing    & \texttt{1·pay} &   -- &   -- &  8.7 &   -- & 34.9 & 36.1 \\
\circled{2} W-route storage         & \texttt{2}     & 36.1 & 27.6 & 31.0 & 79.2 & 88.9 & 60.2 \\
\circled{3} ID modification         & \texttt{3}     &   -- & 14.0 &   -- &   -- & 12.0 &  0.7 \\
\circled{4} valid locks             & \texttt{4·lk}  & 76.7 &   -- & 57.1 & 99.8 & 100 & 64.9 \\
\circled{4} per-ID counters         & \texttt{4·id}  & 15.7 & 38.1 & 18.5 & 99.7 & 88.9 & 62.7 \\
\circled{5} response demultiplexing & \texttt{5}     &   -- &   -- &  8.7 &   -- & 28.5 & 18.5 \\
\midrule
select registers                    & \texttt{sel}   & 66.9 & 64.4 & 46.4 & 65.4 & 59.3 & 55.7 \\
address decode                      & \texttt{dec}   &   -- & 65.2 & 14.6 & 99.7 & 99.5 & 40.0 \\
handshake, ports                    & \texttt{hs}    &   -- & 48.6 &   -- &   -- & 50.2 &   -- \\
payload fields                      & \texttt{pay}   &  3.7 &  4.6 &  1.8 &  0.5 & 26.4 & 30.6 \\
\bottomrule
\end{tabular}
\par\vspace{3pt}
{\raggedright\scriptsize
\% of testable injections; FL/PO/PR: FLOP/PORT/PRIM; keys label
Fig.~\ref{fig:vulnerability}; --: no sites.\par}
\vspace{-5pt}
\end{table}

\begin{table}[!t]
\caption{Area, maximum frequency, and critical-path delay.}
\vspace{-6pt}
\label{tab:cost}
\centering\footnotesize
\setlength{\tabcolsep}{4pt}
\renewcommand{\arraystretch}{1.03}
\begin{tabular}{lrrr}
\toprule
\textbf{Design} & \textbf{Area} & \textbf{$f_\mathrm{max}$} & \textbf{Delay} \\
\midrule
Baseline & $1.00\times$ & 2.33\,GHz & --      \\
TMRG-AXI & $5.04\times$ & 1.72\,GHz & +35.1\% \\
relAXI   & $3.22\times$ & 1.45\,GHz & +60.7\% \\
\bottomrule
\end{tabular}

\vspace{2pt}
{\centering\scriptsize GF12, normalized at 1\,GHz, AW/AR-registered configuration. Delay: critical-path increase over the baseline, as in Table~\ref{tab:sota}; computed from unrounded $f_\mathrm{max}$.\par}
\vspace{-15pt}
\end{table}
\section{Conclusion}
\label{sec:conclusion}

relAXI protects every site inside an AXI4 crossbar against a single soft error, an SEU or an SET: it SECDED-encodes the payload, triplicates the
control logic and state, and eliminates the five SPOFs where triplicated
control selects, stores, or modifies a codeword, which neither scheme covers
alone. Each fault is bounded to one masked replica, one correctable codeword
bit, or a repair in the next idle cycle. In $3\times10^{6}$ single-fault
injections at RTL and gate level, relAXI produces no dangerous outcome,
against 3.88--4.98\% for the unprotected crossbar, at $3.22\times$ the
unprotected area, 36.1\% less than TMRG-AXI, and a 16\% lower $f_\mathrm{max}$. Registering W, B, and R would shorten the critical path at one cycle of latency per channel. relAXI also prevents SEU accumulation in the control state by removing a masked SEU before a second
one arrives: in $2\times10^{6}$ two-fault injections it produces no dangerous
outcome, whereas TMRG-AXI shows transaction misroutes on a same-cycle upset of
two replicas.

\end{document}